\documentclass[pdflatex,sn-mathphys-num]{sn-jnl}

\usepackage{graphicx}%
\usepackage{multirow}%
\usepackage{amsmath,amssymb,amsfonts}%
\usepackage{amsthm}%
\usepackage{mathrsfs}%
\usepackage[title]{appendix}%
\usepackage{xcolor}%
\usepackage{textcomp}%
\usepackage{manyfoot}%
\usepackage{booktabs}%
\usepackage{algorithm}%
\usepackage{algorithmicx}%
\usepackage{algpseudocode}%
\usepackage{listings}%
\usepackage{comment}

\theoremstyle{thmstyleone}%
\theoremstyle{thmstyletwo}%

\theoremstyle{thmstylethree}%
\definecolor{darkgreen}{RGB}{0,100,0}

\renewcommand{\rmdefault}{cmr}

\makeatletter

\renewcommand{\normalsize}{\@setfontsize\normalsize{10pt}{11pt}}

\renewcommand{\Titlefont}{\normalfont\sffamily\bfseries\fontsize{17.28}{18}\selectfont\raggedright}
\renewcommand{\Authorfont}{\normalfont\fontsize{10}{11}\selectfont\raggedright}
\renewcommand{\addressfont}{\normalfont\fontsize{9}{10.5}\selectfont\raggedright}
\renewcommand{\abstractfont}{\normalfont\fontsize{9}{10.5}\selectfont\leftskip=0pt\rightskip=0pt}
\renewcommand{\abstractheadfont}{\normalfont\sffamily\bfseries\fontsize{9}{10.5}\selectfont}

\renewcommand{\section}{\@startsection{section}{1}{0pt}{-30pt plus -3pt minus -2pt}{15pt plus 2pt minus 1pt}{\normalfont\sffamily\bfseries\fontsize{12}{14}\selectfont}}
\renewcommand{\subsection}{\@startsection{subsection}{2}{0pt}{-20pt plus -3pt minus -2pt}{12pt plus 2pt minus 1pt}{\normalfont\sffamily\bfseries\fontsize{10}{12}\selectfont}}

\makeatother

\renewcommand{\footnotesize}{\fontsize{9}{10.5}\selectfont}

\begin{document}

\title[Schr\"{o}dinger's Alarming Phenomenon]
{Schr\"{o}dinger's Alarming Phenomenon}

\author{\fnm{Edward W.} \sur{Kolb}}
\email{Rocky.Kolb@uchicago.edu}
\equalcont{Contributing author}

\author{\fnm{Jingyuan} \sur{Wang}}
\email{jywang7@uchicago.edu}
\equalcont{Jingyuan Wang was the principal author of this work.}

\affil{\orgdiv{Kavli Institute for Cosmological Physics}, \orgname{The University of Chicago}, \orgaddress{\street{5640 S.\ Ellis Ave.}, \city{Chicago}, \postcode{60637}, \state{Illinois}, \country{U.S.A.}}}

\abstract{In this paper we present a discussion of the 1939 paper by Erwin Schr\"odinger in which, for the first time, the phenomenon of particle production caused by the expansion of the Universe is proposed. We review the paper both in the context of 1939 physics and cosmology, and also from a modern perspective. We discuss a few of Schr\"odinger's missteps while keeping sight of the fact that he had a remarkable intuitive insight.}


\maketitle

\section{Introduction}\label{sec:intro}

Cosmological Gravitational Particle Production (CGPP) is the phenomenon of particle creation in an expanding Universe solely due to the particle's interaction with an evolving cosmological gravitational background.  It is  appreciated that CGPP plays an important role in the evolution of the Universe, including the generation of temperature anisotropies in the cosmic microwave background, the production of a primordial gravitational wave background, and the possible origin of dark matter, dark radiation, and the baryon asymmetry.

Our modern treatment of CGPP arises from the foundational papers of Leonard Parker, starting with his Ph.D.\ thesis in 1966 \cite{Parker:1966}\footnote{The thesis was reissued in Ref.\ \cite{Parker:2507.05372}} and continuing in a series of papers in the 1960s and 1970s by Parker \cite{parker1968particle, parker1969quantized,parker1971quantized} and Parker with collaborators \cite{Parker:1974qw,Fulling:1974pu,Fulling:1974zr,Ford:1977in}. A very nice review of Parker's pioneering contributions can be found in the paper of Ferreiro, Navarro-Salas, and Pla \cite{Ferreiro:2025abc}.

Almost 30 years before Parker's original paper, in 1939 Erwin Schr\"odinger proposed that the expanding universe could create particles \cite{schro1939proper}. Apparently, Parker was unaware of Schr\"odinger's 1939 paper \cite{Ferreiro:2025abc} in the 1960s, but knew about it in 1972 \cite{Parker1972Backscattering}.

While Parker's investigation in the 1960s employed quantum field theory, Schr\"odinger's 1939 paper used quantum mechanics.  He demonstrated that a wave traveling in one direction in an expanding universe could be ``backscattered.''  He interpreted this backscattering as the creation of particles. Although we point out several missteps of Schr\"odinger, one should not lose sight of the fact that this is a remarkable insight.

In his 1939 paper, Schr\"odinger appreciated that he discovered  a ``phenomenon of outstanding importance,'' \cite{schro1939proper} but the paper was largely forgotten.  It seems that Schr\"odinger himself only referred to the paper once, in a 1940 paper correcting some of the errors in the 1939 paper \cite{schrodinger1940maxwell}.  The 1939 paper wasn't cited again until 1960, and even today it has fewer than 400 citations.  In Table \ref{table:citationhistory}, we give the results of a literature search for citations to Schr\"odinger's 1939 paper.

\begin{table}[htbp]
    \centering
    \caption{Citation counts for Schr\"odinger's 1939 paper,
    \textit{The proper vibrations of the expanding universe} \cite{schro1939proper} from two indicated sources. Schr\"odinger (1940) \cite{schrodinger1940maxwell} cites
    his 1939 paper, but this citation is not indexed by
    either Google Scholar or NASA ADS. Apart from this
    self-citation, the earliest citation we have
    identified is by A.~Peres (1960).}
    \label{tab:citation-counts}

    \renewcommand{\arraystretch}{1.3}

    \begin{tabular*}{0.85\textwidth}
        {@{\extracolsep{\fill}}lcc@{}}
        \toprule
        \textbf{Period} &
        \textbf{Google Scholar} &
        \textbf{NASA ADS}  \\
        \midrule
        1939--1969 & 5  & 2  \\
        1970--1979 & 15 & 11  \\
        1980--1989 & 12 & 4  \\
        1990--1999 & 37 & 20  \\
        2000--2009 & 52 & 34 \\
        2010--2014 & 71 & 38 \\
        2015--2019 & 80 & 43 \\
        2020--2024 & 80 & 55  \\
        2025--2026 & 48 & 27 \\
        \midrule
        \textbf{Total} & \textbf{400}
                       & \textbf{234} \\
        \bottomrule
    \end{tabular*}

    \label{table:citationhistory}

    \par\vspace{8pt}
    \noindent\hfill
    {\footnotesize\itshape Last updated: December 18, 2026.}
    \par
\end{table}

In this paper we review Schr\"odinger's 1939 paper from a modern perspective and discuss the limitations in his analysis.  In Sec.\ 2 we review the status of cosmology and relativistic quantum wave equations in 1939.  In Sec.\ 3 we dig into Schr\"odinger's paper.  In Sec.\ 4 we re-examine Schr\"odinger's calculations from a modern quantum field theory perspective.  Section 5 discusses Schr\"odinger's foresight and limitations of his analysis.  Section 6 discusses the ``alarming phenomenon'' Schr\"odinger uncovered and the alarming times in which it was discovered.  Section 7 presents a brief conclusion.  There are two technical appendices. 

\section{Before 1939}\label{sec:before1939}
\subsection{General relativity and cosmological models}

After Einstein completed his theory of general relativity in 1915~\cite{einstein1915feldgleichungen}, he applied his theory to the universe. In 1917, he proposed a homogeneous, isotropic, spatially closed, and static cosmological solution to the Einstein equations, known as the Einstein static universe~\cite{einstein1917kosmologische}. It contains uniformly distributed pressureless matter, and a cosmological constant is necessarily introduced to maintain the static state. In the same year, de Sitter proposed another cosmological solution to the Einstein equations, the de Sitter universe, which is also spatially closed with a positive cosmological constant, but contains no matter~\cite{de1917relativity,deSitter:1917zz}.\footnote{Although de Sitter spacetime is now typically described in expanding coordinates, it was initially regarded as a static cosmological model~\cite{kragh2006conceptions}.}

In 1922, Friedmann considered a set of cosmological solutions with pressureless matter, positive spatial curvature, and a time dependent curvature radius, showing that the Einstein equations allow non-static cosmological solutions~\cite{friedman1922krummung}. Later in 1924, he generalized his analysis to a spatially open universe with negative spatial curvature~\cite{friedmann1924moglichkeit}.

In 1927, Lemaître independently studied a spatially closed, expanding universe, and further proposed that the expansion of the universe could explain the observed galaxy redshifts~\cite{lemaitre1927univers}. In 1929, Hubble observationally established the linear relation between distance and radial velocity of extragalactic nebulae, which provided observational evidence for the expansion of the universe~\cite{hubble1929relation}. One year later, Eddington theoretically showed that the Einstein static universe is unstable under homogeneous perturbations~\cite{eddington1930instability}. Meanwhile, Eddington recognized the importance of Lemaître's work. In the following years, he continued to discuss expanding universe models through papers, lectures, and books, which brought Lemaître's work to wider attention, and brought the expanding universe models into mainstream astronomical discussion~\cite{kragh2006conceptions}.

After 1930, the expansion of the universe was no longer just a mathematical possibility, but an important topic in cosmological research. In 1931, Tolman studied a non-static universe filled with black-body radiation as a thermodynamic fluid~\cite{Tolman:1931zz}. In 1932, without introducing a cosmological constant, Einstein and de Sitter proposed a spatially flat expanding universe model filled with pressureless matter, known as the Einstein-de Sitter model~\cite{EinsteinandDesitter1932}. In the mid-to-late 1930s, Robertson and Walker proved from a geometric perspective that, under the assumption of spatial homogeneity and isotropy, the spacetime metric must take the form~\cite{robertson1935kinematics,walker1937milne}\footnote{Walker uses the radial coordinate $r=S_K(\chi)$, in which the metric is given by $\mathrm{d} s^2=c^2 \mathrm{d}t^2 - R^2(t)\left[\mathrm{d}r^2/(1-Kr^2)+r^2 \mathrm{d}\Omega_2^2\right]$.}
\begin{equation}
    \mathrm{d} s^2 = c^2 \mathrm{d} t^2 - R^2(t) \left[\mathrm{d}\chi^2 + S_K^2(\chi) \,\mathrm d\Omega_2^2\right],\label{FLRW}
\end{equation}
where $K$ is the spatial curvature parameter, $R(t)$ is an arbitrary function of cosmic time, representing the radius of spatial curvature for $K\neq0$, $\mathrm d\Omega_2^2 = \mathrm d\theta^2 + \sin^2\theta \,\mathrm d\varphi^2$ is the metric on the unit two-sphere, and
\begin{equation}
    S_K(\chi)=
    \begin{cases}
        \sin\chi, & K=1\,(\text{spatially closed universe}),\\
        \chi, & K=0\,(\text{spatially flat universe}),\\
        \sinh\chi, & K=-1\,(\text{spatially open universe}).
    \end{cases}
\end{equation}
The metric in Eq.~\eqref{FLRW} is now known as the Friedmann--Lemaître--Robertson--Walker (FLRW) metric.

\subsection{The search for a relativistic quantum wave equation}

In 1926, Schrödinger established wave mechanics, and wrote his famous non-relativistic wave equation, the Schrödinger equation~\cite{schrodinger1926quantisierung1,schrodinger1926quantisierung2,schrodinger1926quantisierung3,schrodinger1926quantisierung4}, 
\begin{equation}
    i\hbar\frac{\partial\psi}{\partial t} = \left(-\frac{\hbar^2}{2m}\nabla^2 + V\right) \psi.
\end{equation}
In the same year, many physicists, including Klein, Fock, De Broglie, Gordon, and Schrödinger himself, derived closely related second-order relativistic generalizations of the Schrödinger equation through different methods~\cite{klein1926quantentheorie,fock1926schrodingerschen,fock1926invariante,de1926remarques,gordon1926comptoneffekt, schrodinger1926quantisierung4, kragh1984equation}. These equations later became known as the Klein--Gordon equation,
\begin{equation}
    \left(\square+\frac{m^2c^2}{\hbar^2} \right) \psi = 0.
\end{equation}

However, at that time, the Klein--Gordon equation was generally regarded as a candidate wave equation for the electron, rather than for a scalar particle. Under this interpretation, it faced some difficulties. First, it failed to correctly describe the fine structure of the hydrogen atom. Second, as a second-order wave equation, the Klein--Gordon equation could not fit naturally into the emerging single-particle formalism of quantum mechanics~\cite{Kragh1981genesis}. 

In 1928, Dirac constructed a relativistic wave equation first order in time for the electron~\cite{dirac1928quantum}, known as the Dirac equation,
\begin{equation}
 \left(i\hbar \gamma^\mu \partial_\mu - mc\right)\psi = 0.
\end{equation}
The Dirac equation naturally admits positive- and negative-energy branches of solutions. In 1928, the negative-energy branch lacked a satisfactory physical interpretation.

In 1930, Dirac proposed the hole theory to resolve the negative-energy difficulty of the Dirac equation, in which a missing electron, i.e., the hole in the Dirac sea, was identified as a positively charged particle~\cite{dirac1930theory}. Initially, he identified the hole with the proton. Later, in 1931, he revised his interpretation and predicted that the hole was a new, unobserved particle, the anti-electron~\cite{dirac1931quantised}. This particle has the same mass as the electron but the opposite charge. It was finally discovered by Anderson in 1932~\cite{anderson1932apparent} and was later called the positron. In 1933--1934, Fock, Furry, Oppenheimer, and Heisenberg recast the Dirac hole theory as a quantum field theory of electrons and positrons through second quantization~\cite{fock1933theorie, furry1934theory, heisenberg1934bemerkungen}.

The discovery of the positron and its theoretical explanation motivated the transition from the single-particle picture of quantum mechanics to the picture of quantum field theory. In 1934, Pauli and Weisskopf reinterpreted the Klein--Gordon equation. They interpreted $\psi$ as a complex scalar field, rather than as a wave function, and quantized it~\cite{PauliWeisskopf1934}. After quantization, the positive-frequency part of the field operator corresponded to the particle annihilation operator, and the negative-frequency part corresponded to the anti-particle creation operator. Furthermore, Pauli and Weisskopf reinterpreted the conserved current of the Klein--Gordon equation as the charge current, rather than as the probability current. In particular, the time component of the conserved current was reinterpreted as charge density, rather than as probability density, which resolved the problem of non-positive-definite $j^0$ under the probability interpretation.

\section{Schrödinger's 1939 paper}\label{sec3}
In the context of physics discussed in the previous section, in this section we mainly review the content related to particle production in Schrödinger's 1939 paper, {\it The Proper Vibrations of the Expanding Universe} \cite{schro1939proper} (hereafter referred to as the \textit{Proper Vibrations} paper.)

\subsection{The choice of field and cosmological background}

In \textit{Proper Vibrations} Schrödinger studied the behavior of real and complex scalar fields in a spatially closed, non-static universe with the metric 
\begin{equation}
    \mathrm ds^2 = c^2 \mathrm dt^2 - R^2\left[ \mathrm d\chi^2+\sin^2\chi(\mathrm d\theta^2+\sin^2\theta \,\mathrm d\varphi^2)\right],
\end{equation}
where $R(t)$ is the radius of spatial curvature at time $t$.

In the opening paragraph of his paper, he gave two arguments explaining why he chose to study a closed and dynamical cosmological model. The first one is \textit{``Wave mechanics imposes an a priori reason for assuming space to be closed."} In Schrödinger's view, the discreteness of spatial eigenmodes could explain the observed atomicity of light and matter. However, this is incorrect from today's perspective. The atomicity that Schr\"odinger was after, namely the fact that a given mode of the field is excited in integer quanta, arises from field quantization, which is independent of spatial geometry. The second argument was \textit{``Einstein's theory of gravitation imposes an a priori reason for assuming space to be, if closed, expanding or contracting; for this theory does not admit of a stable static solution,"} which is an accepted statement from today's perspective.

Although what he was truly interested in was to study the behavior of the electromagnetic field and the Dirac field in such a universe, for technical simplicity he studied real and complex scalar fields as simplified models of light and matter, respectively. They are described by the second-order wave equation in covariant form (Eq.\ (2) in \textit{Proper Vibrations}):
\begin{equation}
    g^{\alpha\beta} \psi_{;\alpha;\beta} + \mu^2\psi
    = \frac{1}{\sqrt{-g}}\frac{\partial}{\partial x^\alpha}\left(g^{\alpha\beta}\sqrt{-g}\frac{\partial\psi}{\partial x^\beta}\right) + \mu^2\psi = 0,\label{second-order wave eqn}
\end{equation}
with $\mu=0$ for light and $\mu = {mc}/{\hbar}$ for material particles. As it turns out, his simplified models for light and matter is inappropriate for reasons that will be discussed in Sec.~\ref{sec:foresighthindsight}.

\subsection{Conservation law and general solution}

The wave equation in Eq.~\eqref{second-order wave eqn} admits a conservation law:
\begin{equation}
    \frac{d}{dt}\iiint \left(\psi^*\frac{\partial \psi}{\partial t} - \psi\frac{\partial \psi^*}{\partial t} \right) R^3 \sin^2\chi\sin\theta \,\mathrm d\theta \,\mathrm d \varphi\,\mathrm d \chi=0.
\end{equation}

After separation of variables $\psi(\chi,\theta,\varphi,t) = \omega(\chi,\theta,\varphi) f(t)$, Schrödinger obtained the equation of motion for $f(t)$,
\begin{equation}
    R^{-3}\frac{d}{dt}\left(R^3 \frac{df}{dt}\right)+\frac{c^2 n\left(n+2\right)}{R^2}f+c^2\mu^2 f=0.\label{eom_f}
\end{equation}
Here, the factor $n(n+2)$ arises from the eigenvalues of the spatial Laplacian on the unit three-sphere, with $n=0,1,2,\ldots$. For each $n$, $f(t)$ is taken as a combination of two linearly independent solutions to Eq. \eqref{eom_f}, and then $\psi$ can be written as a superposition of proper vibrations:
\begin{equation}
    \psi(\chi,\theta,\varphi,t) = \sum_{n=0}^{+\infty} \sum_{\ell=0}^n \sum_{m=-\ell}^{\ell}
    \omega_{n\ell m}(\chi,\theta,\varphi)\left[ A_{n\ell m} f_{n,1}(t)+B_{n\ell m} f_{n,2}(t)\right].
\end{equation}
When $R=\text{const}$, for a given spatial mode, $f(t)$ is of the form\footnote{Following Schr\"odinger's notation, we suppress the mode indices in the following discussion.}
\begin{equation}
    f(t)= A_{n\ell m} e^{2\pi i\nu_n t} + B_{n\ell m}e^{-2\pi i\nu_n t}.
\end{equation}
Schrödinger argued that, to assign a general physical meaning to the separation, if $f(t)$ has the form $e^{2\pi i \nu t}$ during an initial period of constant $R$ or slowly varying $R$, and, after an arbitrary intermediate period, $R$ returns to constancy or approximate constancy, then $f(t)$ has to finally return to the form $A e^{2\pi i \nu' t}$, not to the form $A e^{2\pi i \nu' t} + B e^{-2\pi i \nu' t}$. However, he didn't see any reason for $f(t)$ to behave rigorously in this way. He called the phenomena that the positive- and negative-frequency terms can not be rigorously separated in the course of time ``the alarming phenomenon." For light, he interpreted the phenomenon as reflection; for matter particles, he interpreted the phenomenon as pair production.

Next, Schrödinger studied the alarming phenomena in two specific cases: 1) when $R$ varies slowly; 2) when $R$ varies linearly in time.

\subsection{When the scale factor varies slowly} 

Introducing a new variable $\tau$ by $\mathrm d\tau = R^{-3}\mathrm d t$, the equation of motion for $f(t)$ becomes
\begin{equation}
    \frac{\mathrm d^2 f}{\mathrm d \tau^2} = - \left[c^2 n(n+2)R^4 + c^2\mu^2 R^6\right]f,\label{eom_f_tau}
\end{equation}
In the adiabatic regime, in terms of $t$, the general solution to Eq.~\eqref{eom_f_tau}
is of the form
\begin{equation}
    f = A e^{2\pi i\nu t} + B e^{-2\pi i\nu t},\label{general_solution}
\end{equation}
where the parameters $A, B$ and $\nu$ slowly vary with time.

Applying Ehrenfest's law of adiabatic transformation (the adiabatic principle) separately to the real and imaginary parts of Eq.~\eqref{general_solution} yields
\begin{equation}
    |A|^2 + |B|^2 \sim \frac{1}{\nu R^3}.
\end{equation}
In addition, applying the conservation law yields
\begin{equation}
    |A|^2 - |B|^2 \sim \frac{1}{\nu R^3}.
\end{equation}
Thus, if $B$ was initially zero, then it will remain zero in course of time. Schrödinger concluded that, to the degree of approximation of Ehrenfest's theorem, there is no mixing between positive- and negative-frequency branches.

\subsection{When the scale factor varies linearly in time}

When $R$ varies linearly in time, namely $R=a+bt$, the new variable $\tau$ is\footnote{For $b>0$, the integral in Eq.~(\ref{eq:tau_integral}) (Eq.(26) in \textit{Proper Vibrations}) is ill-defined because it crosses $R=0$ at $t=-a/b$. However, Schr\"odinger's expression $\tau = -{1}/{2bR^2}$ can be understood as coming from $\tau= - \int_t^{+\infty} \frac{\mathrm d t}{(a+bt)^3}$, which also satisfies $\mathrm{d}\tau = R^{-3} \mathrm{d}t$.}
\begin{equation}
    \tau = \int_{-\infty}^{t} \frac{\mathrm d t}{(a+bt)^3}=- \frac{1}{2bR^2}.\label{eq:tau_integral}
\end{equation}
In terms of $\tau$, the equation of motion for $f(t)$ becomes
\begin{equation}
    \frac{\mathrm d^2 f}{\mathrm d\tau^2} + \left( \frac{c^2n(n+2)}{4b^2\tau^2} - \frac{c^2\mu^2}{8b^3\tau^3}\right)f=0.\label{eom_f_linear}
\end{equation}

For light ($\mu=0$), two linearly independent solutions to Eq.~(\ref{eom_f_linear}) are
\begin{equation}
    f=\frac{1}{R} R^{\pm i\kappa},\quad \kappa=\sqrt{\frac{c^2n(n+2)}{b^2}-1}.
    \label{Schrodinger's solution for light}
\end{equation}
Therefore, the two progressive waves, traveling  in opposite directions, along a great circle,
\begin{equation}
    \psi= f e^{in\varphi}=\frac{1}{a+bt}e^{i\left[n\varphi\pm \kappa\ln(a+bt)\right]},
\end{equation}
remain rigorously separated at any time, though Schr\"odinger noted that ``\textit{they are not true exponential waves.}"

For material particles ($\mu \neq 0$), by introducing two new variables $z = \mu cR/b = \mu ca/b + \mu ct$ and $w(z)= zf$, Eq.~(\ref{eom_f}) becomes
\begin{equation}
    \frac{\mathrm d^2 w}{\mathrm dz^2} + \frac{1}{z}\frac{\mathrm d w}{\mathrm d z} + \left(1+\frac{\kappa^2}{z^2}\right)w =0,\label{Bessel_eqn}
\end{equation}
which is a Bessel equation of order $i\kappa$. The two linearly independent solutions to the Bessel equation can be chosen as $H^{(1)}_{i\kappa}(z)$ and $H^{(2)}_{i\kappa}(z)$. Using the steepest descent method, Schrödinger obtained the asymptotic forms of Hankel functions, in the limit where $\kappa$ and $z$ are enormously great, whereas $z/\kappa$ is of moderate order,
\begin{equation}
    H^{(1)}_{i\kappa}(z) = \frac{(1-i)e^{\kappa\pi/2}}{\sqrt{\pi z \cosh\alpha}} e^{i\kappa(\coth\alpha-\alpha)},\quad
    H_{i\kappa}^{(2)}(z)= \frac{(1+i)e^{-\kappa\pi/2}}{\sqrt{\pi z \cosh\alpha}} e^{-i\kappa(\coth\alpha-\alpha)},
\end{equation}
with $\sinh\alpha=\kappa/z$.
Thus, up to irrelevant constant prefactors, two independent solutions for $f(t)$ are
\begin{equation}
    f_+(t) = z^{-3/2}(\cosh\alpha)^{-1/2}e^{i\kappa(\coth\alpha-\alpha)},\quad f_-(t)= z^{-3/2}(\cosh\alpha)^{-1/2}e^{-i\kappa(\coth\alpha-\alpha)}.
\end{equation}
These two solutions are of the forms $f_+\sim A(z,\kappa)e^{i\Phi}$ and $f_-\sim A(z,\kappa)e^{-i\Phi}$, respectively, and separated within the approximation. Therefore, Schr\"odinger concluded that, to the degree of approximation of the asymptotic formulae, there is no secularly accumulated pair production.

\section{Re-examination of \textit{Proper Vibrations} from a modern QFT perspective}\label{sec:re-examination}

In this section, we re-examine Schrödinger's calculation in Sec. \ref{sec3} from the modern QFT perspective, and we adopt natural units with $\hbar=c=1$.

\subsection{Complex scalar fields in FLRW spacetimes}

We consider a complex scalar field in spatially-closed, flat, and open FLRW spacetimes. The metrics for all three geometries can be written in a unified form,
\begin{equation}
    \mathrm{d} s^2 =  \mathrm{d} t^2 - a^2(t) \left[\mathrm{d}\chi^2 + S_K^2(\chi) \,\mathrm d\Omega_2^2\right],\label{general_FLRW_metric}
\end{equation}
where $a(t)$ is the scale factor, corresponding to $R(t)$ in Eq.~\eqref{FLRW}.
In terms of conformal time, defined by $\mathrm d\eta=\mathrm dt/a(t)$, the metric becomes
\begin{equation}
    \mathrm d s^2 =a^2(\eta)\left[\mathrm d\eta^2 - \mathrm d\Omega_K^2\right],
\end{equation}
where $\mathrm d\Omega_K^2 = \mathrm{d}\chi^2 + S_K^2(\chi) \,\mathrm d\Omega_2^2$ is the bracketed spatial line element in Eq.~\eqref{general_FLRW_metric}. The Ricci scalar $\mathcal{R}$ for all three geometries can also be written in a unified form
\begin{equation}
    \mathcal{R} 
    = 6\left[\frac{\ddot a}{a} + \frac{\dot a^2}{a^2} +\frac{K}{a^2} \right]
    = \frac{6}{a^2}\left[\frac{a''}{a}+ K\right],\label{eq:unified_R}
\end{equation}
where an overdot denotes differentiation with respect to cosmic time $t$, and a prime denotes differentiation with respect to conformal time $\eta$.

The action of a complex scalar field of mass $m$ is
\begin{equation}
    S = \int \mathrm d^4 x \sqrt{-g}\left[g^{\mu\nu}\partial_\mu \phi^* \partial_\nu \phi - (m^2 + \xi R)\phi^*\phi\right],
\end{equation}
where $\xi$ is the curvature coupling. Varying the action with respect to $\phi^*$ and $\phi$ gives the equations of motion for $\phi$ and $\phi^*$, respectively,
\begin{equation}
    \left(\square+m^2+\xi R \right)\phi=0, \quad \left(\square+m^2+\xi R\right)\phi^*=0,\label{eom_phi}
\end{equation}
where
\begin{equation}
    \square \phi= \ddot\phi + 3\frac{\dot a}{a} \dot\phi -\frac{1}{a^2}\Delta_K\phi,
\end{equation}
and $\Delta_K$ is the Laplacian for the spatial metric $d\Omega_K^2$. For each geometry, $\Delta_K$ has a complete set of eigenfunctions $Y_\lambda$,
\begin{equation}
    \Delta_K Y_\lambda = - \Lambda(\lambda) Y_\lambda,
\end{equation}
where
\begin{equation}
    \Lambda(\lambda) = 
    \begin{cases}
        n(n+2), & K=+1, \lambda=(n,\ell,m), n=0,1,2,..., \ell=0,1,...,n, m=-\ell,...,\ell,\\
        |\mathbf{k}|^2, & K=0, \lambda = \mathbf{k}\in \mathbb{R}^3,\\
        1+q^2,& K=-1, \lambda=(q,\ell,m), q\in [0,\infty), \ell = 0,1,..., m=-\ell,...,\ell.
    \end{cases}
\end{equation}
In the following, we use the unified notation $\sum_\lambda$ for $\sum_{n,\ell,m}$, $\iiint d^3 \mathbf{k}/(2\pi)^3$, and $\sum_{q,\ell,m}$.

Expanding the field $\phi$ in the basis of $Y_\lambda$, $\phi=\sum_\lambda q_\lambda Y_\lambda$, and then substituting it into Eq.~(\ref{eom_phi}), we obtain the equation of motion for $q_\lambda$,
\begin{equation}
    \ddot q_\lambda + 3\frac{\dot a}{a} \dot q_\lambda + \left(\frac{\Lambda(\lambda)}{a^2} + m^2 +\xi R \right) q_\lambda = 0.
\end{equation}
In terms of conformal time, it becomes
\begin{equation}
    q_\lambda'' + 2\frac{a'}{a} q_\lambda' + \left(\Lambda(\lambda) + a^2 m^2 +\xi a^2 R \right) q_\lambda = 0.
\end{equation}
Rescaling the field as $\chi_\lambda=aq_\lambda$, yields
\begin{equation}
    \chi_\lambda''+ \omega_\lambda^2 \chi_\lambda=0,
\end{equation}
where 
\begin{equation}
    \omega^2_\lambda=\Lambda(\lambda)+a^2m^2+\xi a^2 R -\frac{a''}{a}.
\end{equation}

\subsection{Cosmological gravitational particle production}

After canonical quantization, the rescaled field operator $\hat \chi$ can be expanded as
\begin{equation}
    \hat\chi(\eta,\mathbf x) = \sum_\lambda\left[
    \hat{a}_\lambda u_\lambda(\eta)Y_\lambda(\mathbf x)
    +
    \hat{b}_\lambda^\dagger u_\lambda^* Y_\lambda^*(\mathbf x)
    \right],
\end{equation}
where $\hat{a}_\lambda$ and $\hat{b}_\lambda^\dagger$ are particle annihilation operator and antiparticle creation operator, respectively. $u_\lambda$ is a solution to the mode equation
\begin{equation}
    u_\lambda''+\omega_\lambda^2 u_\lambda=0,
\end{equation}
satisfying the Wronskian normalization condition
\begin{equation}
    u_\lambda {u_\lambda^*}' - u_\lambda' u_\lambda^* = i.
\end{equation}
If $\omega_\lambda$ is asymptotically adiabatic at the early and late time, we can naturally choose 
\begin{equation}
        u_\lambda^{\text{in}} = \frac{1}{\sqrt{2\omega_\lambda(\eta)}}\exp{\left(
        -i\int^\eta \omega_\lambda(\eta')d\eta'
        \right)}, \quad \text{as }\eta\to -\infty,
\end{equation}
and
\begin{equation}
        u_\lambda^{\text{out}} = \frac{1}{\sqrt{2\omega_\lambda(\eta)}}\exp{\left(
        -i\int^\eta \omega_\lambda(\eta')d\eta'
        \right)}, \quad \text{as }\eta\to +\infty.
\end{equation}
$u_\lambda^{\text{in}}$ and $u_\lambda^{\text{out}}$ can be related by Bogoliubov transformation,
\begin{equation}
    u_\lambda^{\text{in}} = \alpha_\lambda u_\lambda^{\text{out}} + \beta_\lambda u_\lambda^{\text{out}*},\quad |\alpha_\lambda|^2 - |\beta_\lambda|^2 = 1.
\end{equation}
For $K=\pm 1$, the corresponding in and out operators are related by
\begin{equation}
    \hat{a}_\lambda^{\text{out}} = \alpha_\lambda \hat{a}_\lambda^{\text{in}} + (-1)^m \beta_\lambda^* \hat{b}_{\bar{\lambda}}^{\text{in}\dagger}, \quad\text{and}\quad
    \hat{b}_{\bar\lambda}^{\text{out}} = \alpha_\lambda \hat{b}_{\bar\lambda}^{\text{in}} + (-1)^m \beta_\lambda^* \hat{a}_{\lambda}^{\text{in}\dagger},
\end{equation}
where
\begin{equation}
    \bar{\lambda} = 
    \begin{cases}
        (n, \ell, -m), & K=+1,\\
        (q, \ell, -m), & K=-1.
    \end{cases}
\end{equation}
For $K=0$, the corresponding in and out operators are related by
\begin{equation}
    \hat{a}_\lambda^{\text{out}} = \alpha_\lambda \hat{a}_\lambda^{\text{in}} + \beta_\lambda^* \hat{b}_{\bar{\lambda}}^{\text{in}\dagger}, \quad\text{and}\quad
    \hat{b}_{\bar\lambda}^{\text{out}} = \alpha_\lambda \hat{b}_{\bar\lambda}^{\text{in}} + \beta_\lambda^* \hat{a}_{\lambda}^{\text{in}\dagger},
\end{equation}
where $\bar{\lambda} = -\mathbf{k}$.

Define in-vacuum $|0_{\text{in}}\rangle$ and out-vacuum $|0_{\text{out}}\rangle$ by
\begin{equation}
    \hat{a}_\lambda^{\text{in}}|0_{\text{in}}\rangle =0,\,\hat{b}_\lambda^{\text{in}}|0_{\text{in}}\rangle=0 \quad \text{and} \quad 
    \hat{a}_\lambda^{\text{out}}|0_{\text{out}}\rangle =0,\,\hat{b}_\lambda^{\text{out}}|0_{\text{out}}\rangle=0, 
\end{equation}
then the expected particle and antiparticle occupation numbers for mode $\lambda$ are given by
\begin{equation}
    \langle0_\text{in}| \hat{N}_\lambda^{\text{out}}|0_\text{in}\rangle 
    = 
    \langle0_\text{in}| \hat{a}_\lambda^{\text{out}\dagger}\hat{a}_\lambda^{\text{out}}|0_\text{in}\rangle = |\beta_\lambda|^2, 
\end{equation}
and
\begin{equation}
    \langle0_\text{in}| \hat{\bar N}_\lambda^{\text{out}}|0_\text{in}\rangle 
    = 
    \langle0_\text{in}| \hat{b}_\lambda^{\text{out}\dagger}\hat{b}_\lambda^{\text{out}}|0_\text{in}\rangle = |\beta_\lambda|^2. 
\end{equation}

\subsection{Real scalar fields in FLRW spacetimes}

For the real scalar case, by imposing the reality condition $\hat\chi^\dagger = \hat\chi$ on the field, we can get
\begin{equation}
    \hat\chi(\eta,\mathbf{x}) = \sum_\lambda 
    \left[
    \hat a_\lambda u_\lambda Y_\lambda(\mathbf x)+ \hat a_\lambda^\dagger u_\lambda^* Y_\lambda^*(\mathbf x)
    \right],
\end{equation}
where $\hat a_\lambda$ and $\hat{a}_\lambda^\dagger$ are the particle annihilation and creation operators, respectively. The Bogoliubov transformation of the operators for the real scalar case is
\begin{equation}
    \hat a_{\lambda}^{\text{out}} =
    \begin{cases}
        \alpha_\lambda \hat a_{\lambda}^{\text{in}} + (-1)^m \beta_\lambda^* \hat{a}_{\bar \lambda}^{\text{in}\dagger},& K=\pm 1,\\
        \alpha_\lambda \hat a_{\lambda}^{\text{in}} + \beta_\lambda^* \hat{a}_{\bar \lambda}^{\text{in}\dagger},& K=0.
    \end{cases}
\end{equation}
Define in-vacuum $|0_{\text{in}}\rangle$ and out-vacuum $|0_{\text{out}}\rangle$ by
\begin{equation}
    \hat{a}_\lambda^{\text{in}}|0_{\text{in}}\rangle=0, 
    \quad \text{and} \quad \hat{a}_\lambda^{\text{out}}|0_{\text{out}}\rangle=0,
\end{equation}
and the expected particle occupation number for mode $\lambda$ is given by
\begin{equation}
    \langle 0_{\text{in}}|\hat{N}_{\lambda}^{\text{out}}|0_{\text{in}}\rangle = |\beta_\lambda|^2.
\end{equation}

\subsection{The linearly expanding universe}

Consider a linearly expanding universe, namely a universe with scale factor $a(t)$  linear in cosmic time, 
\begin{equation}
    a(t)=a_0+bt, 
\end{equation}
where $b>0$ is a constant, then the conformal time is $\eta = \frac{1}{b}\ln(a_0+bt)+\text{constant}$.

In \textit{Proper Vibrations}, Schrödinger considered a minimally coupled field with $\xi=0$.  For $m=0$, the frequency $\omega_\lambda = \sqrt{\Lambda(\lambda)-b^2}$ is a constant. Therefore, when $\Lambda(\lambda)>b^2$, $u_\lambda^{\text{in}}$ and $u_\lambda^{\text{out}}$ differ only by a phase, and we have
\begin{equation}
    |\beta_\lambda|^2=0,
\end{equation}
namely, no particles are produced. In particular, for the spatially closed geometry, where $K=+1$ and $\Lambda=n(n+2)$, the two linearly independent solutions for $q_\lambda$ are
\begin{equation}
    q_\lambda = \frac{1}{a} e^{\pm i\omega_\lambda \eta},
\end{equation}
which coincide with Schrödinger's solutions in Eq.~\eqref{Schrodinger's solution for light} after replacing $R$ with $a$. The rescaled modes $aq_\lambda  = e^{\pm i\omega_\lambda \eta}$ are exponential waves in conformal time.

For $m\neq 0$, by introducing the new variable $z=ma/b$, the mode equation becomes
\begin{equation}
    \frac{\mathrm d^2 u_\lambda}{dz^2}+\frac{1}{z}\frac{\mathrm d u_\lambda}{\mathrm dz} + \left(1+\frac{\kappa^2}{z^2}\right) u_\lambda = 0,\label{mode_eqn for massive particles}
\end{equation}
where $\kappa^2 = \Lambda(\lambda)/b^2 -1$. Schrödinger solved this equation asymptotically in the regime where $\kappa$ and $z$ are both large, while $z/\kappa$ is moderate. In this regime, the adiabaticity parameter is
\begin{equation}
    \left|\frac{\omega_\lambda'}{\omega_\lambda^2}\right|=\frac{z^2}{(\kappa^2+z^2)^{3/2}} \sim \mathcal{O}\left(\frac{1}{\kappa}\right)\ll 1.
\end{equation}
Hence, there is no significant particle production.

Beyond this approximation, if we extend the linearly expanding background to the range $0<a<+\infty$, we can then define the in and out vacua as $a\to 0^+$ and $a\to +\infty$, respectively, and exactly calculate the expected particle occupation number $|\beta_\lambda|^2$:
\begin{equation}
    |\beta_\lambda|^2= \frac{1}{e^{2\pi\kappa}-1}.\label{exact_beta}
\end{equation}
In the limit $\kappa\to +\infty$, we have $|\beta_\lambda|^2 \to 0$, which recovers the asymptotic result. The derivation of Eq.~\eqref{exact_beta} is shown in Appendix~\ref{exact calculation}. For comparison, the computation for a conformally coupled field is shown in Appendix~\ref{conformal coupling}.

\section{Schrödinger's foresight and limitations}
\label{sec:foresighthindsight}

In \textit{Proper Vibrations} Schrödinger studied the Klein--Gordon equation on a dynamical cosmological background. Within the framework of wave mechanics, he derived the mode equations for the proper vibrations, and discussed how the evolution of the universe could affect these proper vibrations in several specific cases. In particular, he discussed whether the positive- and negative-frequency branches of a spatial mode could remain separate in the course of time. The mixing of positive- and negative-frequency branches is the key mathematical structure in the calculation of cosmological gravitational particle production.

Although Schr\"odinger's choice of a closed cosmological model was consistent with observations at that time, his reasoning based on the atomicity of matter was not correct.  In fact, the assumption of a closed universe is not necessary for Schr\"odinger's main conclusions in \textit{Proper Vibrations}. Although the spatial eigenmodes and their spectral structures are different in the three geometries, in a flat or open universe with linear expansion, the positive- and negative-frequency branches still remain separated for a massless, minimally coupled scalar field, while those of a massive, minimally coupled scalar field can mix during non-adiabatic evolution, i.e., particle production can occur.

Furthermore, from the perspective of modern cosmology, Schr\"odinger's choice of the linearly expanding universe is unusual. As mentioned in Sec.~\ref{sec:before1939}, in the early 1930s, Tolman, Einstein and de Sitter had already studied radiation-dominated and matter-dominated cosmological models. For a spatially flat universe with $\Lambda=0$, the corresponding expansion laws are $a(t)\propto t^{1/2}$ and $a(t)\propto t^{2/3}$, respectively. For a spatially closed universe with $\Lambda=0$, these power laws still approximately hold at early times, but at later times, the evolution of the universe significantly deviates from these power laws, and the universe eventually begins to contract. For $\Lambda=0$, regardless of spatial curvature, the linear expansion requires $\rho+3p=0$, which corresponds to neither pressureless matter nor radiation. In \textit{Proper Vibrations}, Schr\"odinger presumably chose linear expansion to make the problem analytically tractable. For a general expansion law, the mixing between positive- and negative-frequency branches can occur for both massless and massive minimally coupled scalar fields.

Schr\"odinger did not quantize the field, specify in and out modes, introduce particle annihilation and creation operators, or define in and out vacua. Thus, he actually did not define the concept of a particle in the sense of modern quantum field theory. 

Another limitation of Schrodinger's 1939 work lies in the choice of the wave equations he studied. From a modern perspective, he described light and material particles using massless and massive minimally coupled scalar fields, respectively. However, Maxwell's theory is conformally invariant in four-dimensional spacetime,\footnote{The fact that the conformal coupling of the photon to gravity precludes particle creation was known by Parker in this thesis \cite{Parker:1966} and appears in Ref.\ \cite{parker1969quantized} and  explicitly demonstrated by Parker in Ref. \cite{Parker1972Backscattering}.} while a massless, minimally coupled scalar field is not. Therefore, the conclusion in \textit{Proper Vibrations} that the positive- and negative-frequency branches of ``light" remain separated arose from the special properties of the linearly expanding universe, rather than from conformal invariance. This correct conclusion was, in some sense, a happy accident. 

Similarly, he modeled matter fermions by a massive minimally coupled scalar field. The conformal invariance for a matter fermion is broken only by its mass term. Thus, a better analogy would be a massive conformally coupled scalar field, rather than a massive minimally coupled scalar field. Sch\"odinger studied Maxwell's and Dirac's equations directly in his subsequent 1940 paper~\cite{schrodinger1940maxwell}, in which he showed that the positive- and negative-frequency branches of the Maxwell field and the massless Dirac field remain rigorously separated in the course of time for any expansion law. For the massive Dirac field, he again showed that its two branches remain approximately separated in the adiabatic regime for linear expansion, but was unable to prove that they remain rigorously separated for a general expansion law, and suggested that such separation does not hold for massive particles in general. In particular, he acknowledged the valuable help of his friend, Wolfgang Pauli, who suggested dealing with the six-vector of the electromagnetic field rather than its potential and solved the spatial part of Maxwell's equations.

From the perspective of wave mechanics, for ``light'', Schr\"odinger interpreted the mixing of the two branches as the reflection of light. For ``material particles'', in the regime that Schr\"odinger studied in \textit{Proper Vibrations}, namely in the limit $\kappa\to+\infty$, there is no particle production, while it is nonzero for finite $\kappa$ ($\kappa$ was defined in Eq.~\eqref{Schrodinger's solution for light}). Schr\"odinger presciently interpreted the potential mixing of the two branches as pair production.  

Although he did not give a unified description of quantum field theory for light and material particles, he anticipated that the expanding universe itself can produce particles, a remarkably prescient observation. Approximately three decades later, Parker developed a systematic quantum field theory description of cosmological gravitational particle production~\cite{parker1968particle, parker1969quantized,parker1971quantized}.

\section{Schrödinger's alarming phenomenon and times}\label{alarmingpt}

\subsection{Schrödinger's alarming phenomenon}\label{alarmingp}

Several times in \textit{Proper Vibrations} Schrödinger refers to the possibility of creation of particles due to the expansion of the universe as ``alarming.''  He also used the ``alarming'' phrase in his 1940 paper \cite{schrodinger1940maxwell}. He never explicitly states why he was found the prospect alarming. If one imagines the creation of one particle per Hubble time (today, 10 Gyr) per Hubble volume (today, $10^{57}$km$^3$) with an energy of the inverse of the Hubble constant (today $10^{-33}$eV), it doesn't see so alarming; at the very least it is not in conflict with observation.  One might speculate that Schrödinger might have thought it signaled a breakdown of quantum mechanics or general relativity or expanding cosmological models. 

But perhaps Schrödinger did appreciate the potential importance of particle production by expansion.  In the introduction section of \textit{Proper Vibrations} Schrödinger writes: ``Generally speaking this [particle creation] is a phenomenon of outstanding importance.   With particles it would mean the production or annihilation of matter, merely by the expansion.''  We note thirty years after \textit{Proper Vibrations}, in his foundational 1968 paper \textit{Particle Creation in the Expanding Universe} \cite{parker1968particle} Parker stated: ``However, for the early stages of a Friedmann expansion it [particle creation] may well be of great cosmological significance, especially since it seems inescapable if one accepts quantum field theory and general relativity.'' Parker did not speculate what a great cosmological significance might be.  

The great cosmological significance of particle creation in the expanding universe was not realized until the development of cosmological models of inflation in the early 1980s.  It is particle creation in expansion that leads to fluctuations in the temperature of the cosmic microwave background and the generation of gravitational waves (see, e.g., Ref.\ \cite{Baumann:2022mnh}).

\subsection{Schrödinger's alarming times}\label{alarmingt}

\textit{Proper Vibrations} was received by the journal \textit{Physica} on 21 August 1939 and published in the issue of October 1939. The Second World War in Europe began in the period between submission and publication.  Also notable is there is no affiliation listed for Schrödinger.  These two facts are not unrelated.

Here we point out the circumstances faced by Schrödinger at the time the paper was written.  For more details, we suggest \textit{Schrödinger, Life and Thought} by Walter Moore \cite{Moore1989}.

In 1939 Schrödinger was a stateless refugee. To follow his worldline: Schrödinger, a native Austrian, left his position at the University of Zurich in 1927 to assume the chair vacated by the statutory retirement of Max Planck at the University of Berlin.  In the early 1930's Schrödinger spoke out against the Nazis and was entered in Nazi records as ``politically unreliable'' and marked for future retribution \cite{Moore1989}, which put his position, indeed his life, at risk.  Schrödinger left Berlin for a position at the University of Oxford.  Unhappy at Oxford, a period  he described as his ``exile,'' he yearned to return to cosmopolitan Europe, and in 1936 he took a position in Graz, Austria (perhaps not the most cosmopolitan European city, but only 200 km from Vienna).  Thinking he would be free of the Nazis was a miscalculation of the political situation that was, in his words, an ``unprecedented stupidity.''  Indeed the Nazi Anschluss of Austria occurred in March 1938.  Five months later, in a curt note he was dismissed from his position at the University of Graz.  On September 14, 1938 Schrödinger and his wife escaped from Austria to Rome with 10 marks and two suitcases. He was met in Rome by Enrico Fermi, who loaned him 400 Lire (which was never repaid).  (In 1936, Schrödinger had been elected to the Pontifical Academy of Sciences, but a cloistered life in the Vatican was not tenable.)  In another misjudgment of the political situation, Schrödinger thought that with war between Germany and France looming, a safe haven would be Belgium!  It was from Belgium that Schrödinger completed \textit{Proper Vibrations}.  After the submission of \textit{Proper Vibrations} Schrödinger and his wife traveled through England to neutral Dublin (overcoming the issue that technically he was an enemy alien), arriving in October 1939 at the time \textit{Proper Vibrations} was published.  He remained at the Dublin Institute for Advanced Study until 1956 when he returned to his native Austria where he lived until his death in 1961.

\section{Conclusion}\label{sec13}

As discussed in the Introduction, the modern view of CGPP started with the pioneering work of Leonard Parker in the 1960s.  Parker's development was grounded in modern quantum field theory.  However, there was a paper 30 years earlier by Erwin Schrödinger who conceptualized that an expanding Universe could lead to particle creation.  His approach was based on relativistic quantum mechanics rather than quantum field theory.  Although we discussed several missteps of Schrödinger, he grasped the concept that an expanding Universe can create particles. 

\bigskip
\bigskip

\backmatter

\bmhead{Acknowledgments}

The authors thank Xu Han for useful discussions and Antonio Ferreiro, Silvia Pla, and Jos\'e Salas for useful comments.  LLMs (Chatgpt and Claude) were used to assist with the history survey in Sec.~\ref{sec:before1939}. This work was supported by the Kavli Institute for Cosmological Physics at the University of Chicago.

\begin{appendices}

\section{Exact calculation of $|\beta_\lambda|^2$ for the minimally coupled field}\label{exact calculation}

The general solution to the Bessel equation of order $i\kappa$ in Eq.~\eqref{mode_eqn for massive particles} can be written equivalently in terms of Bessel functions or Hankel functions:
\begin{equation}
    u_\lambda(z) = A_\lambda J_{-i\kappa}(z)+ B_\lambda J_{i\kappa}(z)
    \quad\text{or}\quad
    u_\lambda(z) = C_\lambda H_{-i\kappa}^{(1)}(z)+D_\lambda H_{i\kappa}^{(2)}(z).
\end{equation}

At early times $z \to 0$ and $\omega_\lambda\to b\kappa$, the natural choice of $u_\lambda^{\text{in}}$ is
\begin{equation}
    u_\lambda^{\text{in}} \to \frac{1}{\sqrt{2b\kappa}} e^{-ib\kappa\eta}.
\end{equation}
For small $z$, the Bessel functions are approximately
\begin{equation}
    J_{-i\kappa}(z)=\frac{(z/2)^{-i\kappa}}{\Gamma(1-i\kappa)} \propto e^{-ib\kappa\eta},
\end{equation}
and
\begin{equation}
    J_{i\kappa}(z)=\frac{(z/2)^{i\kappa}}{\Gamma(1+i\kappa)} \propto e^{+ib\kappa\eta}.
\end{equation}
Therefore, we can naturally choose $J_{-i\kappa}$ as the early-time positive-frequency branch. Up to a constant phase,
\begin{equation}
    u_\lambda^{\text{in}}(z) 
    = \sqrt{\frac{\pi}{2b\sinh{(\pi\kappa)}}} J_{-i\kappa}(z) .
\end{equation}

At late times $z\to+\infty$ and $\omega_\lambda \to bz$, the natural choice of $u_{\lambda}^{\text{out}}$ is
\begin{equation}
    u_{\lambda}^{\text{out}} \to \frac{1}{\sqrt{2bz}}e^{-iz}.
\end{equation}
For large $z$, the Hankel functions are approximately
\begin{equation}
    H_{-i\kappa}^{(1)}=\sqrt{\frac{2}{\pi z}} e^{-\pi\kappa/2-i\pi/4} e^{+iz}, 
\end{equation}
and
\begin{equation}
    H_{i\kappa}^{(2)}=\sqrt{\frac{2}{\pi z}} e^{-\pi\kappa/2+i\pi/4} e^{-iz}.
\end{equation}
Therefore, we can naturally choose $H_{i\kappa}^{(2)}$ as the late-time positive-frequency branch,
\begin{equation}
    u_\lambda^{\text{out}}(z)=\frac{1}{\sqrt{2bz}} e^{-iz}
    = \sqrt{\frac{\pi}{4b}} e^{\pi\kappa/2 - i\pi/4} H_{i\kappa}^{(2)}(z),
\end{equation}
and $H_{-i\kappa}^{(1)}$ as the late-time negative-frequency branch,
\begin{equation}
    u_\lambda^{\text{out}*}(z)=\frac{1}{\sqrt{2bz}} e^{+iz}
    = \sqrt{\frac{\pi}{4b}} e^{\pi\kappa/2 + i\pi/4} H_{-i\kappa}^{(1)}(z).
\end{equation}

By using the identity
\begin{equation}
    J_{-i\kappa}(z)=\frac{1}{2}\left[
    H_{-i\kappa}^{(1)}(z)
    +H_{-i\kappa}^{(2)}(z)
    \right]
    = \frac{1}{2}\left[
    H_{-i\kappa}^{(1)}(z)
    +e^{\pi\kappa} H_{i\kappa}^{(2)}(z)
    \right],
\end{equation}
we obtain
\begin{equation}
    u_\lambda^{\text{in}} = 
    \frac{e^{i\pi/4}}{\sqrt{1-e^{-2\pi\kappa}}}u_\lambda^{\text{out}} + \frac{e^{-i\pi/4}}{\sqrt{e^{2\pi\kappa}-1}} 
    u_\lambda^{\text{out}*},
\end{equation}
and
\begin{equation}
    |\beta_\lambda|^2 = \frac{1}{e^{2\pi\kappa}-1}.
\end{equation}

\section{ Conformally coupled field}\label{conformal coupling}

For $m=0,\xi=1/6$, $\omega_\lambda^2=\Lambda(\lambda)+K$ is a constant. Thus, when $\omega_\lambda^2>0$, $u_\lambda^{\text{in}}$ and $u_\lambda^{\text{out}}$ differ only by a phase, yielding
\begin{equation}
    |\beta_\lambda|^2=0,
\end{equation}
namely, no particles are produced.

For $m\neq 0,\,\xi=1/6$, in terms of the variable $z$, the mode equation is
\begin{equation}
    \frac{\mathrm d^2 u_\lambda}{dz^2}+\frac{1}{z}\frac{\mathrm d u_\lambda}{\mathrm dz} + (1+\frac{\kappa_c^2}{z^2}) u_\lambda = 0,
\end{equation}
where
\begin{equation}
    \kappa_c^2=\frac{\Lambda(\lambda)+K}{b^2}.
\end{equation}
By replacing $\kappa$ with $\kappa_c$ in Eq.~\eqref{exact_beta}, we obtain the exact expression of $|\beta_\lambda|^2$ for massive, conformally coupled field,
\begin{equation}
    |\beta_\lambda|^2 = \frac{1}{e^{2\pi\kappa_c}-1}.
\end{equation}
This result was obtained by Chitre and Hartle \cite{Chitre:1977zz}.

\end{appendices}

\bibliography{sn-bibliography}

\end{document}